\documentclass[11pt,a4paper]{article}

\usepackage[margin=2.5cm]{geometry}
\usepackage[T1]{fontenc}
\usepackage{lmodern}
\usepackage{amsmath,amssymb}
\usepackage{graphicx}
\usepackage[font=small,labelfont=bf]{caption}
\usepackage{authblk}
\usepackage[authoryear,round]{natbib}
\usepackage{microtype}
\usepackage[hidelinks]{hyperref}
\hypersetup{
  pdftitle={Linear stability analysis of pulsatile viscoelastic channel flow},
  pdfauthor={Duosi Fan, Chiyu Xie}
}

\newcommand{\doi}[1]{doi: \href{https://doi.org/#1}{\nolinkurl{#1}}}

\numberwithin{equation}{section}
\DeclareMathAlphabet{\tensorfont}{OT1}{phv}{b}{sl}
\newcommand{\Wi}{\mbox{\textit{Wi}}}
\newcommand{\Wo}{\mbox{\textit{Wo}}}
\newcommand{\De}{\mbox{\textit{De}}}
\newcommand{\favg}[1]{\left\langle #1 \right\rangle_{F}}

\title{Linear stability analysis of pulsatile viscoelastic channel flow}
\author[1]{Duosi Fan}
\author[1,2,3]{Chiyu Xie}
\affil[1]{School of Astronautics, Beihang University, Beijing 100191, China}
\affil[2]{Ningbo Institute of Technology, Beihang University, Ningbo, 315100, China}
\affil[3]{State Key Laboratory of High-Efficiency Reusable Aerospace Transportation Technology, Beijing,~102206,~China}
\date{\small Corresponding author: Chiyu Xie, \href{mailto:xiechiyu@buaa.edu.cn}{xiechiyu@buaa.edu.cn}}

\begin{document}
\maketitle

\begin{abstract}
   We investigate the linear stability of pulsatile viscoelastic channel flow using
   Floquet analysis, focusing on the elasticity-modified Tollmien-Schlichting (TS)
   wall mode in the inertia-dominated regime. Employing an analytical time-periodic
   base flow, we show that sufficiently strong fluid elasticity can reverse the
   stabilizing effect of high-frequency pulsation. For instance, at a Womersley
   number $\Wo=13$, pulsation stabilizes Newtonian flow but destabilizes its viscoelastic
   counterpart at high Weissenberg numbers ($\Wi$). We identify a crossover Womersley
   number, $\Wo^*$, separating pulsation-induced destabilization from stabilization.
   Its dependence on $\Wi$ is non-monotonic, exhibiting a slight decrease at lower
   $\Wi$ followed by a pronounced rise at higher $\Wi$. This increase becomes more
   pronounced as the solvent-to-total viscosity ratio decreases, thereby substantially
   extending the destabilizing frequency range. A Floquet averaged perturbation
   kinetic energy analysis reveals distinct mechanisms governing this stability
   transition. At weak elasticity, Reynolds stress production remains the primary
   energy source, and stabilization with increasing Wo stems mainly from its suppression.
   At strong elasticity, however, positive polymer stress work becomes the dominant
   energy source while Reynolds stress production acts as an energy sink. Although
   polymer stress work increases with $\Wo$, concurrent rises in solvent viscous
   dissipation and negative Reynolds stress production outweigh this input, driving
   stabilization. These findings demonstrate that elasticity fundamentally alters
   both the stability response to pulsation and the energetic origin of the
   frequency-dependent transition.
\end{abstract}

\section{Introduction}\label{sec:intro}

Pulsatile flows are ubiquitous in physiological and engineering systems, yet
the stability analysis of pulsatile flows remains challenging due to the inherent
unsteadiness. Plane channel flow provides a canonical configuration for investigating
hydrodynamic stability under pulsatile forcing on account of its simple geometry
and known analytical laminar solution \citep{pierLinearNonlinearDynamics2017}.
The pulsation is characterized by the relative flow rate amplitude $A_b$ and the
dimensionless frequency, known as the Womersley number $\Wo=h\sqrt{\Omega/\nu}$.
Here, $h$ is the channel half-height, $\Omega$ is the angular frequency, and $\nu$
is the kinematic viscosity. The Womersley number represents the relative importance
of unsteady inertial effects and viscous diffusion. Existing literature have established
that pulsation can either stabilize or destabilize the classical Tollmien-Schlichting
(TS) mode in the plane channel flow, depending on the pulsation amplitude and frequency
\citep{groschStabilitySteadyTimedependent1968, hallStabilityPoiseuilleFlow1975, vonkerczekInstabilityOscillatoryPlane1982}.
\citet{pierLinearNonlinearDynamics2017} systematically demonstrated
that pulsation induces destabilization at lower Womersley numbers, with the strongest
effect near $\Wo\simeq7$, and stabilization at $\Wo\gtrsim13$ via Floquet analysis.
\citet{pierOptimalEnergyGrowth2021} investigated the transient
dynamics through optimal energy growth and identified enormous amplification during
the deceleration phase of a pulsation cycle. In addition, \citet{kernTransientLinearStability2021}
used the optimally time-dependent modes to characterize intracyclic perturbation
dynamics, highlighting the key role of TS-like structures over a broad range of pulsation
amplitudes and frequencies.

Viscoelastic fluids have
attracted considerable attention owing to their remarkable drag reduction properties
in turbulent wall-bounded flows \citep{wangMaximumDragReduction2023,linAsymptoticDragReduction2025,zhangMaximumDissipationReduction2025}.
Beyond turbulent drag reduction, fluid elasticity can also substantially modify
the stability of wall-bounded shear flows. At high Reynolds numbers, the classical TS
or wall mode persists in steady viscoelastic channel flows, with its stability threshold
influenced by polymer elasticity and solvent viscosity \citep{sureshkumarLinearStabilityAnalysis1995, zhangLinearStabilityAnalysis2013, brandiDNSLSTStability2019}.
In particular, the critical Reynolds number first decreases and then increases with
increasing elasticity \citep{sadanandanViscoelasticEffectsStability2002, zhangLinearStabilityAnalysis2013}.
A distinct instability mechanism was identified by \citet{khalidCentremodeInstabilityViscoelastic2021, khalidContinuousPathwayElastoInertial2021},
who showed that a viscoelastic center mode can become unstable at substantially
lower Reynolds numbers, with a phase speed approaching the maximum base flow velocity.
Many researchers have demonstrated that both elasticity-modified TS mode and center mode can be linked to possible transition
routes to elasto-inertial turbulence (EIT), a distinct turbulent state observed
in polymer solutions \citep{samantaElastoinertialTurbulence2013,dubiefElastoInertialTurbulence2023,beneitezTransitionRouteElastic2024,khalidRoleFiniteExtensibility2025}.

In time-periodic viscoelastic flows, the interaction between polymer relaxation and the
imposed forcing frequency may significantly modify the flow stability. Recent linear stability
studies of periodic flows involving other complex fluids have demonstrated that addition
material timescales can influence the flow stability in a nontrivial way. \citet{zhangFlowInstabilityStokes2026}
examined the Stokes layer of Carreau fluids and found that the critical Reynolds
number varies nonmonotonically with the characteristic shear thinning timescale.
In a pulsatile particle-laden channel flow, \citet{rameshFloquetStabilityAnalysis}
showed that the particle relaxation can systematically shift the boundary between
the pulsation induced destabilization and stabilization. For viscoelastic fluids,
previous studies have identified the laminar flow response due to the interaction
between polymer relaxation and periodic forcing, ranging from pronounced resonant
amplification in the confined Stokes layer \citep{casanellasLaminarOscillatoryFlow2011,ortinStokesLayersOscillatory2020}
to more modest flow rate enhancement in pulsatile channel flow \citep{fanAnalyticalFrequencyResponse2026}.

However, how pulsation modifies the linear stability of viscoelastic channel flow remains largely unexplored.
To address this gap, we perform a Floquet stability analysis on a time-periodic viscoelastic base flow,
with special focus on the impacts of elasticity on the stability response to pulsation.
Here, we restrict our attention to the elasticity-modified
TS mode in the inertia-dominated regime, whose response to pulsation has been well
characterized for only Newtonian channel flow \citep{pierLinearNonlinearDynamics2017}.
\section{Methodology}\label{sec:method}
We consider pressure-driven flow of an incompressible Oldroyd-B fluid between two
stationary parallel plates at $y=\pm h$, where $x$ and $y$ denote the streamwise
and wall-normal directions, respectively. The Navier-Stokes equations and Oldroyd-B
constitutive equation are nondimensionalized using the channel half-height $h$ and
the centerline velocity $U_c$ of the corresponding steady Poiseuille flow. The Reynolds
number, Weissenberg number and solvent-to-total viscosity ratio are defined as
\refstepcounter{equation}
\begin{equation*}
    \textit{Re} = \frac{U_c h}{\nu}, \quad
    \Wi = \frac{\lambda U_c}{h}, \quad
    \text{and} \quad
    \beta = \frac{\nu_s}{\nu},
    \tag{\theequation\textit{a--c}}
\end{equation*}
where $\nu$ and $\nu_s$ are the total and solvent kinematic viscosity, respectively,
and $\lambda$ is the polymer relaxation time. The streamwise pressure gradient
is adjusted to maintain a sinusoidally varying flow rate,
\begin{equation}\label{eq:Qt}
    Q(t) = \frac{4}{3} \left(1 + A_b\cos\Omega t\right),
\end{equation}
where $A_b$ is the pulsation amplitude and $\Omega=\Wo^2/\textit{Re}$ is the dimensionless
angular frequency. No-slip boundary conditions are imposed at both walls.

For the prescribed flow rate, the governing equations admit an analytical time-periodic
solution \citep{fanAnalyticalFrequencyResponse2026}. The streamwise velocity profile
is expressed as a Fourier expansion
\begin{equation}
    U(y, t) = \sum_{n=-1}^{1} U^{(n)}(y) \exp(\mathrm{i}n\Omega t),
\end{equation}
where
\refstepcounter{equation}
\begin{equation*}
    U^{(0)} = 1-y^2, \quad \text{and} \quad
    U^{(1)} = \left[U^{(-1)}\right]^*
    = \frac{A_b}{3(1-\tanh\kappa/\kappa)}
    \left(1-\frac{\cosh(\kappa y)}{\cosh\kappa}\right),
    \tag{\theequation\textit{a,b}}
    \label{eq:base_U}
\end{equation*}
with $\kappa=\Wo\sqrt{\mathrm{i}(1 + \mathrm{i}\De)/(1 + \mathrm{i}\beta\De)}$.
Here, $\De=\Wi\Omega$ is the Deborah number and $*$ denotes complex conjugatation.
The corresponding polymer shear and streamwise normal stresses are given by
\refstepcounter{equation}
\begin{equation*}
    T_{xy}=\sum_{n=-1}^{1}T_{xy}^{(n)}\exp(\mathrm{i}n\Omega t),
\quad \text{and} \quad T_{xx}=\sum_{n=-2}^{2}T_{xx}^{(n)} \exp(\mathrm{i}n\Omega t),
\tag{\theequation\textit{a,b}}
\end{equation*}
with Fourier coefficients
\refstepcounter{equation}
\begin{equation*}
    T_{xy}^{(n)}=\frac{1-\beta}{\textit{Re}}
\frac{\partial_y U^{(n)}}{1+\mathrm in\De}, \quad \text{and} \quad
T_{xx}^{(n)}=\frac{2\Wi}{1+\mathrm in\De}
\sum_{\substack{p+q=n\\p,q\in\{-1,0,1\}}}
T_{xy}^{(p)}\,\partial_yU^{(q)}.
\tag{\theequation\textit{a,b}}
\end{equation*}
The remaining in-plane stress component, $T_{yy}$, vanishes. The laminar velocity $\boldsymbol{U}$
and polymer stress tensor $\tensorfont{T}$ are periodic with period $T=2\pi/\Omega$.

Around the laminar velocity $\boldsymbol{U}$ and polymer stress tensor $\tensorfont{T}$,
the linearized governing equations for the small perturbation velocity $\boldsymbol{u}=(u, v, w)$ and polymer stress tensor
$\boldsymbol{\tau}$ are
\begin{equation}\label{eq:continuity}
    \nabla\cdot\boldsymbol{u} = 0,
\end{equation}
\begin{equation}\label{eq:ns}
    \partial_t\boldsymbol{u}
    +(\boldsymbol{U}\cdot\nabla)\boldsymbol{u}
    +(\boldsymbol{u}\cdot\nabla)\boldsymbol{U}
    =-\nabla p
    +\frac{\beta}{\textit{Re}}\nabla^2\boldsymbol{u}
    +\nabla\cdot\boldsymbol{\tau},
\end{equation}
\begin{equation}\label{eq:ob}
    \partial_t\boldsymbol{\tau}
    +(\boldsymbol{U}\cdot\nabla)\boldsymbol{\tau}
    +(\boldsymbol{u}\cdot\nabla)\mathbf{T} =
    2\operatorname{sym}\left(
        \boldsymbol{\tau}\cdot\nabla\boldsymbol{U}
        +\mathbf{T}\cdot\nabla\boldsymbol{u}
    \right)
    -\frac{\boldsymbol{\tau}}{\Wi}
    +\frac{1-\beta}{\textit{Re}\Wi}
    \left[
        \nabla\boldsymbol{u}
        +\nabla\boldsymbol{u}^{\mathsf{T}}
    \right].
\end{equation}
Perturbations are decomposed into the sum of Fourier modes in homogeneous directions,
which allows each mode to be independently analysed.
Furthermore, the Squire theorem for parallel shear flow of Oldroyd-B model
\citep{bistagninoNonlinearDynamicsViscoelastic2007}
remains applicable to the present pulsatile flow through a rescaling that preserves
the Womersley number $\Wo$ \citep{conradStabilityTimedependentLaminar1965}. Therefore,
we restrict attention to two-dimensional perturbations of the form $f(y,t)\exp(ikx)$
($f$ is either $\boldsymbol{u}$ or $\boldsymbol{\tau}$), where $k$ is the streamwise wavenumber. The perturbation
velocity also satisfies the no-slip boundary condition, i.e., $\boldsymbol{u}(\pm 1, t) = 0$.

The linearized equations (\ref{eq:continuity})--(\ref{eq:ob}) can be written as
$\partial_t\boldsymbol{q}=\mathcal{L}(t)\boldsymbol{q}$, where $\boldsymbol{q}=(\boldsymbol{u}, \boldsymbol{\tau})$
and $\mathcal{L}(t+T)=\mathcal{L}(t)$ is a time-periodic linear operator. The
asymptotic stability of perturbations over successive periods is therefore
determined by Floquet analysis \citep{pierLinearNonlinearDynamics2017}. The Floquet
analysis can be formulated either by decomposing the perturbations as a product of an exponential
temporal factor and a Fourier series of harmonics to obtain an eigenvalue problem \citep{thomasLinearStabilityOscillatory2011,pierLinearNonlinearDynamics2017,tsigklifisAsymptoticStabilityTransient2017}
or by solving $\partial_t\boldsymbol{q}=\mathcal{L}(t)\boldsymbol{q}$ as an initial
value problem over one period to construct the monodromy matrix \citep{ramananStabilityViscoelasticShear1999,tsigklifisAsymptoticStabilityTransient2017}.
We adopt the latter approach. The perturbation velocity is discretized using a
solenoidal Legendre basis $\boldsymbol{\xi}_n(y)$ satisfying the no-slip boundary
conditions \citep{shenEfficientSpectralGalerkinMethod1994,meseguerLinearizedPipeFlow2003},
while the polymer stress components $\tau_{xx}$,
$\tau_{xy}$ and $\tau_{yy}$ are represented by their values at $N+1$ collocation
points. Collecting $N-3$ velocity expansion coefficients and
$3(N+1)$ nodal stress into a state vector $\boldsymbol{x}$ leads to a dynamical
system $\dot{\boldsymbol{x}}=\tensorfont{A}(t)\boldsymbol{x}$
of dimension $4N$, where $\tensorfont{A}(t+T)=\tensorfont{A}(t)$. Following the standard
Floquet formulation \citep{ioossElementaryStabilityBifurcation1990}, the monodromy
matrix $\tensorfont{M}=\tensorfont{X}(T)$ is constructed by solving
\refstepcounter{equation}
\begin{equation*}
    \dot{\tensorfont{X}} = \tensorfont{A}(t)\tensorfont{X}, \quad \text{and} \quad \tensorfont{X}(0) = \tensorfont{I}
    \tag{\theequation\textit{a,b}}
\end{equation*}
over one period.  Time integration is performed using the fifth-order, three-stage
Radau IIA method, which is both A-stable and L-stable \citep{montlaurHighorderImplicitTime2012}.
A constant time step $\Delta t = T/N_t$ is used, where $N_t$ is the number of steps per period.
The eigenvalues $\mu$ of the monodromy matrix $\tensorfont{M}$ are the Floquet multipliers,
related to the complex frequency $\omega=\omega_r+\mathrm{i}\omega_i$ through $\mu=\exp(-\mathrm{i}\omega T)$.
The corresponding temporal growth rate is $\omega_i=\ln|\mu|/T$, with positive and negative values indicating exponential growth and decay, respectively. Neutral stability occurs when the maximum growth rate vanishes.

The numerical method is validated against two limiting cases. In the steady limit ($A_b=0$), the computed temporal growth rates agree with those
reported for Oldroyd-B plane Poiseuille flow \citep{sureshkumarLinearStabilityAnalysis1995,zhangLinearStabilityAnalysis2013}.
In the Newtonian limit, the temporal growth rates agree with those of \citet{pierLinearNonlinearDynamics2017}
and \citet{andrianoAsymptoticAnalysisPulsating2024}, while the critical Reynolds numbers are also in agreement with \citep{pierLinearNonlinearDynamics2017}.
The spatial resolution is increased from $N=96$ to $N=256$  at high $\Wi$ to
resolve the discrete TS mode and distinguish it from the continuous spectrum \citep{sureshkumarLinearStabilityAnalysis1995}.
 All calculations use $N_t=1000$ time steps per period, and further spatial and temporal refinement does not appreciably change the results.
\section{Results and discussion}\label{sec:result}

\begin{figure}[!htbp]
    \centering
    \includegraphics{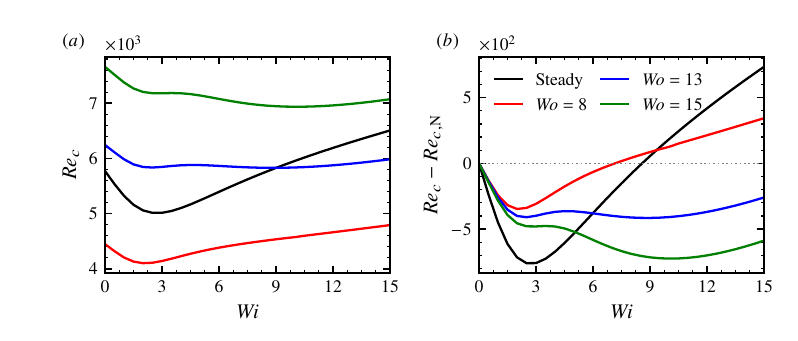}
    \caption{Variation of ($a$) the critical Reynolds number, $\textit{Re}_c$, and ($b$) its
    deviation from the Newtonian counterpart, $\textit{Re}_c-\textit{Re}_{c,N}$, for steady
    and pulsatile Oldroyd-B channel flow at $\beta=0.8$. The
    pulsation amplitude $A_b=0.2$.}
    \label{fig:critical_Re}
\end{figure}

In figure \ref{fig:critical_Re}($a$), we begin by examining the effect of elasticity on
the critical Reynolds number, $\textit{Re}_c$, defined as the minimum Reynolds number along
the marginal stability curve ($\omega_i=0$) in the $(\textit{Re}, k)$ plane. The
corresponding critical wavenumber, $k_c$, remains close to its steady Newtonian counterpart,
$k_c\approx 1.02$. For the steady flow, the critical Reynolds number first
decreases with $\Wi$, attaining a minimum near $\Wi=3$ before increasing at higher $\Wi$.
This non-monotonic behavior indicates an initial
destabilization followed by restabilization, consistent with the results of \citet{sadanandanViscoelasticEffectsStability2002}
and  \citet{zhangLinearStabilityAnalysis2013}. The effect of elasticity is more
clearly revealed in \ref{fig:critical_Re}($b$), which shows the deviation from the
Newtonian critical Reynolds number, $\textit{Re}_c-\textit{Re}_{c,N}$. A similar non-monotonic
trend is observed at $\Wo=8$, although the initial destabilization is less pronounced.
In contrast, at $Wo=13$ and $15$, elasticity remains destabilizing relative to
the Newtonian counterpart throughout the investigated $\Wi$ range, with a larger
reduction in $\textit{Re}_c$ at $\Wo=15$. The opposite effects of elasticity on steady
and pulsatile flows at relatively high $Wi$ indicate that elasticity modifies the
stability response to pulsation.

\begin{figure}[!htbp]
    \centering
    \includegraphics{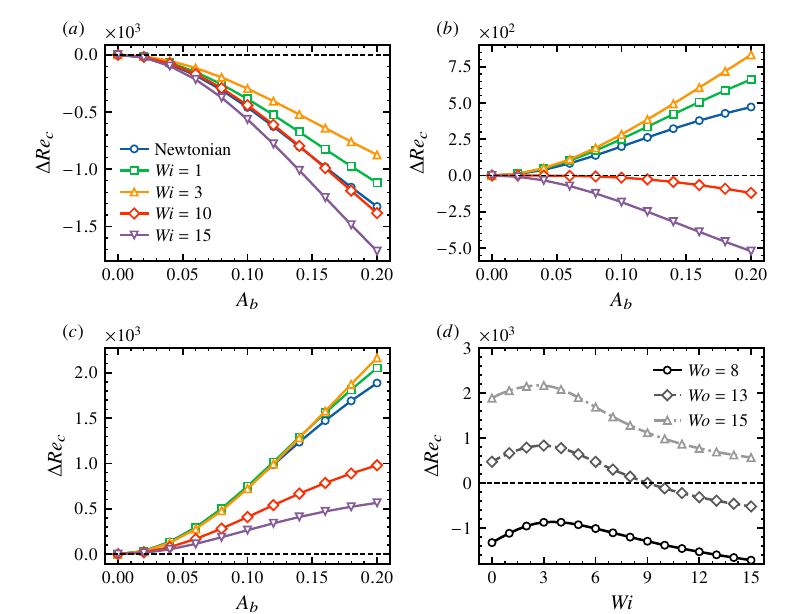}
    \caption{Variation of pulsation-induced shift in the critical Reynolds number, $\Delta \textit{Re}_c$,
    for Newtonian and Oldroyd-B channel flow at $\beta=0.8$ with pulsation amplitude $A_b$
    for ($a$) $\Wo=8$, ($b$) $\Wo=13$ and ($c$) $\Wo=15$. In ($d$),  $\Delta \textit{Re}_c$
    at $A_b=0.2$ is shown as a function of $\Wi$.}
    \label{fig:critical_Re_change}
\end{figure}

To investigate how elasticity modifies the stability response to pulsation, figure
\ref{fig:critical_Re_change}($a$-$c$) shows the pulsation-induced shift in the critical Reynolds
number, $\Delta \textit{Re}_c$, as a function of $A_b$ at $\Wo=8$, $\Wo=13$ and $\Wo=15$, respectively. Here,
$\Delta \textit{Re}_c$ is defined as the difference between the pulsatile and corresponding steady
values at the same $\Wi$. Positive and negative shift of $\textit{Re}_c$ indicate stabilization
and destabilization by pulsation, respectively. For Newtonian flow, pulsation is destabilizing
at $\Wo=8$ but stabilizing at $\Wo=13$ and $15$, consistent with the established
frequency-dependent stability response of pulsatile channel flow \citep{vonkerczekInstabilityOscillatoryPlane1982,pierLinearNonlinearDynamics2017,kernTransientLinearStability2021}.
At $\Wo=8$, pulsation remains destabilizing
for all $\Wi$ considered, with the destabilizing effect initially weakening and
subsequently strengthening as $\Wi$ increases.
At $\Wo=15$, pulsation remains stabilizing,
although its stabilizing effect is substantially reduced at higher $\Wi$.
In figure \ref{fig:critical_Re_change}($b$), a qualitatively
different behavior emerges at $\Wo=13$, where increasing elasticity reverses the
effect of pulsation from stabilization to destabilization. This reversal is more
evident in figure \ref{fig:critical_Re_change}($d$), which compares the
dependence of the pulsation-induced shift on $Wi$ at $A_b=0.2$ for all three Womersley
numbers. In all cases, $\Delta \textit{Re}_c$ initially increases with $\Wi$ subsequently decreases. In particular, at $\Wo=13$, it changes sign near $Wi=9$,
indicating that sufficiently strong elasticity can reverse the stabilizing effect of pulsation.

\begin{figure}[!htbp]
    \centering
    \includegraphics{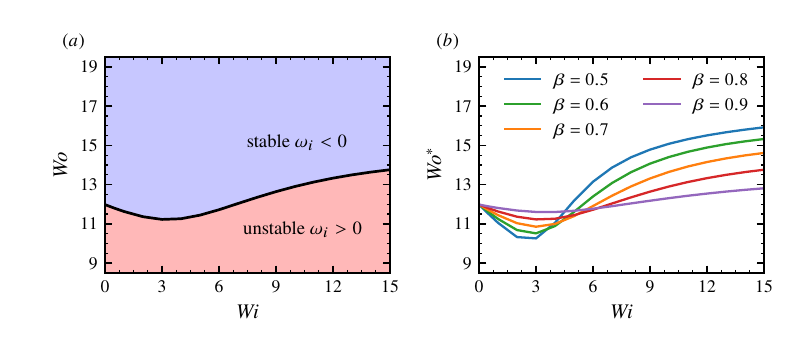}
    \caption{Pulsation-induced stabilization and destabilization at the steady
    critical point for $A_b=0.1$. ($a$) Phase diagram showing regions of destabilization ($\omega_i>0$)
    and stabilization ($\omega_i<0$) in the $(\Wi, \Wo)$ plane at $\beta=0.8$.
    The solid line indicates the crossover Womersley number $\Wo^*$, defined
    by $\omega_i=0$. ($b$) Dependence of $\Wo^*$ on $\Wi$ for different viscosity
    ratios. The temporal growth rate is evaluated at the critical Reynolds
    number and streamwise wavenumber of the corresponding steady flow.}
    \label{fig:transition_Wo_boundary}
\end{figure}

To characterize the transition between pulsation-induced stabilization and destabilization
over a broader parameter space, we adopt a more computationally efficient approach
based on the temporal growth rate, $\omega_i$, evaluated at the critical point $(Re_c, k_c)$ of
the corresponding steady flow \citep{vonkerczekInstabilityOscillatoryPlane1982,kernFloquetStabilityAnalysis2024}.
As demonstrated by \citet{vonkerczekInstabilityOscillatoryPlane1982}, since $\omega_i=0$ in the absence of pulsation
the sign of $\omega_i$ indicates whether pulsation is stabilizing or destabilizing.
For small pulsation amplitudes, the leading order correction to the temporal growth rate is
quadratic in $A_b$ \citep{hallStabilityPoiseuilleFlow1975}, consistent with our
computations for selected parameters up to $A_b=0.1$ (data not shown). Accordingly,
we use the temporal growth rate at $A_b=0.1$
to systematically examine the transition of the pulsation effect with varying $\Wi$ and $\beta$ in figure \ref{fig:transition_Wo_boundary}.

Figure \ref{fig:transition_Wo_boundary}($a$) shows the sign of $\omega_i$
in the $(\Wi, \Wo)$ plane at $\beta=0.8$. The boundary separating
the regions of pulsation-induced destabilization and stabilization defines the
crossover Womersley number, $\Wo^*$. At $\Wo=13$, the transition from stabilization
to destabilization occurs near $\Wi=9$, consistent with the critical Reynolds number
analysis in figure \ref{fig:critical_Re_change}($d$). The dependence of $\Wo^*$ on $\Wi$
is non-monotonic, with a slight decrease at low $\Wi$ followed by an increase
at higher $\Wi$. Thus, sufficiently strong elasticity extends the range of Womersley
numbers over which pulsation is destabilizing. Figure \ref{fig:transition_Wo_boundary}($b$)
further shows that this non-monotonic dependence persists for all viscosity ratios considered. Moreover,
the increase in $\Wo^*$ at higher $Wi$ is more pronounced at lower $\beta$, corresponding
to a greater contribution of polymer stress to the momentum balance.

To elucidate the energetic origin of the elasticity-dependent transition between
pulsation-induced destabilization and stabilization, we examine the energy budget
for the perturbation kinetic energy $E_k=|\boldsymbol{u}|^2/2$. Similar analyses
have been performed for steady viscoelastic channel flow
\citep{zhangLinearStabilityAnalysis2013} and, more recently, for the Stokes
layer of Carreau fluids by \citet{zhangFlowInstabilityStokes2026}. Following \citet{zhangFlowInstabilityStokes2026},
we adopt a Floquet averaged kinetic energy balance for the present pulsatile viscoelastic
flow. The Floquet average is defined as
\begin{equation}
    \favg{f} = \frac{1}{T}\int_{0}^T \int_{-1}^{1}f(y,t)\exp (-2\omega_i t)dydt.
\end{equation}
The perturbation velocity admits a Floquet decomposition $\boldsymbol{u}=\hat{\boldsymbol{u}}(y,t)\exp(-\mathrm{i}\omega t)$,
where $\hat{\boldsymbol{u}}(y, t+T)=\hat{\boldsymbol{u}}(y, t)$ \citep{pierLinearNonlinearDynamics2017}.
Using the no-slip boundary conditions,  we obtain the Floquet averaged kinetic energy balance
\begin{equation}
    \begin{aligned}
        \favg{\partial_t E_k} = 2\omega_i\favg{E_k} = \favg{\mathcal{P}} - \favg{\mathcal{D}_s} + \favg{\mathcal{W}_p},
    \end{aligned}
\end{equation}
where
\refstepcounter{equation}
\label{eq:energy_terms}
\begin{align*}
& \mathcal{P} = -\mathrm{Re} \left(u^*v \partial_y U\right), \quad
\mathcal{D}_s = \frac{\beta}{\textit{Re}}\left(
|\partial_y u|^2+|\partial_y v|^2+k^2|u|^2+k^2|v|^2
\right),
\tag{\theequation\textit{a,b}}\\
& \text{and} \quad
\mathcal{W}_p = -\mathrm{Re}\left[
\tau_{xx}(\mathrm{i}ku)^*
+\tau_{xy}(\partial_y u+\mathrm{i}kv)^*
+\tau_{yy}(\partial_y v)^*
\right],
\tag{\theequation\textit{c}}
\end{align*}
denote Reynolds stress production, solvent viscous dissipation and polymer stress work, respectively.

\begin{figure}[!htbp]
    \centering
    \includegraphics{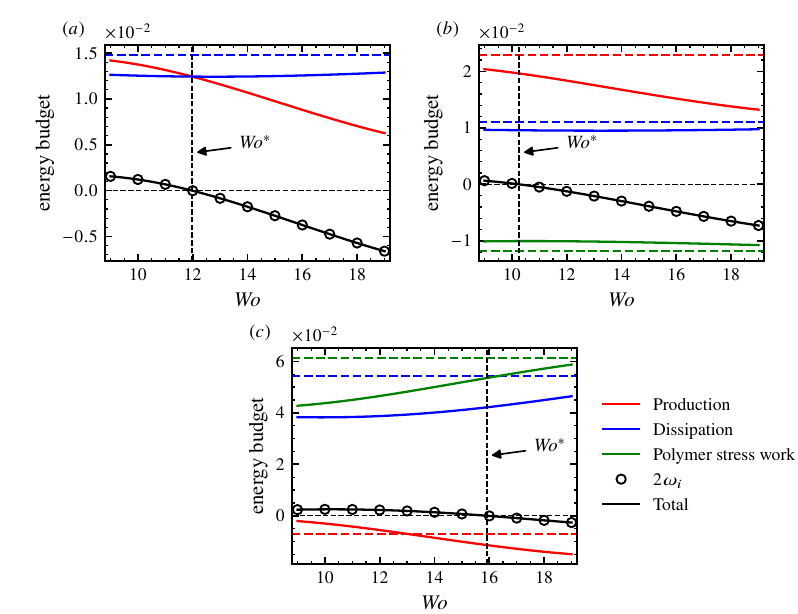}
    \caption{Variation of the Floquet averaged kinetic energy budget with $\Wo$ at $A_b=0.1$ and $\beta=0.5$
    for ($a$) Newtonian, ($b$) $\Wi=3$ and ($c$) $\Wi=15$. All terms are normalized by
    $\favg{E_k}$ and evaluated at the steady critical Reynolds number and wavenumber.
    Horizontal dashed lines indicate the corresponding steady flow budgets,
    while vertical dashed lines mark the crossover Womersley number $Wo^*$.}
    \label{fig:energy_analysis}
\end{figure}

Figure \ref{fig:energy_analysis} presents the normalized perturbation kinetic energy
budget for the pulsatile Newtonian and Oldroyd-B channel flow at $\Wi=3$ and $\Wi=15$. For the Newtonian flow in figure \ref{fig:energy_analysis}($a$),
pulsation reduces viscous dissipation relative to the steady flow, with only a weak
dependence on $\Wo$. This reduction favours destabilization at lower $\Wo$, whereas
stabilization at higher $\Wo$ is associated with a substantial reduction in Reynolds
stress production. A similar suppression of Reynolds stress production at high frequencies was reported
by \citet{herbertEnergyBalanceModulated1972}, although viscous dissipation also increased in that study.
At $\Wi=3$, figure \ref{fig:energy_analysis}($b$) shows qualitatively similar behaviour,
with Reynolds stress production remaining the primary source of perturbation kinetic energy.
However, both solvent viscous dissipation and negative polymer stress work act as energy sinks and vary only weakly with
Consequently, stabilization with increasing $\Wo$ remains primarily associated with
the reduction in Reynolds stress production. Figure \ref{fig:energy_analysis}($c$) shows a fundamentally different energy balance emerges
at $\Wi=15$.
For the steady flow, Reynolds stress production acts as an energy sink, whereas
positive polymer stress work is the sole source of perturbation kinetic energy.
A similar energy balance has been reported
during the later stages of nonmodal transient growth in steady viscoelastic
channel flow \citep{zhangLinearStabilityAnalysis2013,yaoLinearEnergyAnalysis2026}.
Under pulsation, both solvent viscous dissipation and positive polymer stress work
are reduced relative to their steady values. At lower $\Wo$, the combined effect
of reduced viscous dissipation and less negative Reynolds stress production
more than compensates for the reduction in positive polymer work, leading to destabilization.
With increasing $\Wo$, polymer stress work rises substantially, but the concurrent increase
in viscous dissipation and increasingly negative Reynolds stress production dominate
the energy balance, eventually leading to stabilization.
Thus, although the transition from pulsation-induced destabilization to stabilization
with increasing $\Wo$ persists at different levels of elasticity, its
energetic origin differs fundamentally between weak and strong elasticity.

\section{Conclusions}\label{sec:conclusion}
We investigate the Floquet stability of the Tollmien-Schlichting mode in
pulsatile viscoelastic channel flow. Our results show that the transition from pulsation
induced destabilization to stabilization with increasing $\Wo$, previously established for Newtonian
flow \citep{pierLinearNonlinearDynamics2017}, persists in viscoelastic
flow but is substantially modified by elasticity. In particular, at $\Wo=13$, sufficiently
strong elasticity reverses the stabilizing effect of pulsation observed in Newtonian flow.
The crossover Womersley number $\Wo^*$  exhibits a non-monotonic dependence on $\Wi$,
decreasing slightly at weak elasticity before increasing at higher $\Wi$. This increase
becomes more pronounced as the solvent-to-total viscosity ratio decreases, thereby extending the frequency range
over which pulsation is destabilizing.

The Floquet averaged perturbation kinetic energy analysis further reveals distinct
energetic origins of the stability transition. At weak elasticity, the stabilization
with increasing $\Wo$ is primarily associated with a reduction in Reynolds stress
production, while solvent viscous dissipation and negative polymer stress work exhibit
only weak dependence on $\Wo$. At strong
elasticity, however, polymer stress work becomes the dominant source of perturbation
kinetic energy, whereas Reynolds stress production acts as an energy sink.
Stabilization then occurs as the combined increases in solvent viscous dissipation
and negative Reynolds stress production outweigh the enhanced polymer stress work.
These findings show that elasticity not only alters the stability response to pulsation
but also fundamentally reshapes the energetic origin of an otherwise similar frequency-dependent
transition from destabilization to stabilization. A natural extension of present
work is to investigate how pulsation affects the viscoelastic center mode instability,
which has no Newtonian counterpart.

\paragraph{Acknowledgment.}
We are very grateful to the anonymous reviewers.

\paragraph{Funding.}
This research was funded by the National Natural Science Foundation of China through grant
    numbers 12672322, 12302326 and U2341281.

\paragraph{Declaration of interests.}
The authors report no conflict of interest.

\bibliographystyle{plainnat}
\bibliography{references}

@article{andrianoAsymptoticAnalysisPulsating2024,
  title = {On the Asymptotic Analysis of Pulsating Planar {{Poiseuille}} Flow Instabilities},
  author = {Andriano, G. and Passaggia, P. -Y. and Caillol, C. and Higelin, P. and Harambat, F. and Houille, S.},
  year = 2024,
  month = oct,
  journal = {Proc. R. Soc. A.},
  volume = {480},
  number = {2300},
  pages = {20240256},
  issn = {1364-5021, 1471-2946},
  doi = {10.1098/rspa.2024.0256}
}

@article{beneitezTransitionRouteElastic2024,
  title = {Transition Route to Elastic and Elasto-Inertial Turbulence in Polymer Channel Flows},
  author = {Beneitez, M. and Page, J. and Dubief, Y. and Kerswell, R. R.},
  year = 2024,
  month = dec,
  journal = {Phys. Rev. Fluids},
  volume = {9},
  number = {12},
  pages = {123302},
  issn = {2469-990X},
  doi = {10.1103/PhysRevFluids.9.123302}
}

@article{bistagninoNonlinearDynamicsViscoelastic2007,
  title = {Nonlinear Dynamics of the Viscoelastic {{Kolmogorov}} Flow},
  author = {Bistagnino, A. and Boffetta, G. and Celani, A. and Mazzino, A. and Puliafito, A. and Vergassola, M.},
  year = 2007,
  month = nov,
  journal = {J. Fluid Mech.},
  volume = {590},
  pages = {61--80},
  issn = {0022-1120, 1469-7645},
  doi = {10.1017/S0022112007007859}
}

@article{brandiDNSLSTStability2019,
  title = {{{DNS}} and {{LST}} Stability Analysis of {{Oldroyd-B}} Fluid in a Flow between Two Parallel Plates},
  author = {Brandi, A.C. and Mendon{\c c}a, M.T. and Souza, L.F.},
  year = 2019,
  month = may,
  journal = {Journal of Non-Newtonian Fluid Mechanics},
  volume = {267},
  pages = {14--27},
  issn = {03770257},
  doi = {10.1016/j.jnnfm.2019.03.003}
}

@article{casanellasLaminarOscillatoryFlow2011,
  title = {Laminar Oscillatory Flow of {{Maxwell}} and {{Oldroyd-B}} Fluids: {{Theoretical}} Analysis},
  shorttitle = {Laminar Oscillatory Flow of {{Maxwell}} and {{Oldroyd-B}} Fluids},
  author = {Casanellas, L. and Ort{\'i}n, J.},
  year = 2011,
  month = dec,
  journal = {Journal of Non-Newtonian Fluid Mechanics},
  volume = {166},
  number = {23-24},
  pages = {1315--1326},
  issn = {03770257},
  doi = {10.1016/j.jnnfm.2011.08.010}
}

@article{conradStabilityTimedependentLaminar1965,
  title = {The Stability of Time-Dependent Laminar Flow: {{Parallel}} Flows},
  shorttitle = {The Stability of Time-Dependent Laminar Flow},
  author = {Conrad, Peter W. and Criminale, William O.},
  year = 1965,
  month = mar,
  journal = {Journal of Applied Mathematics and Physics (ZAMP)},
  volume = {16},
  number = {2},
  pages = {233--254},
  issn = {0044-2275, 1420-9039},
  doi = {10.1007/BF01587649}
}

@article{dubiefElastoInertialTurbulence2023,
  title = {Elasto-{{Inertial Turbulence}}},
  author = {Dubief, Yves and Terrapon, Vincent E and Hof, Bj{\"o}rn},
  year = 2023,
  journal = {Annual Review of Fluid Mechanics}
}

@article{fanAnalyticalFrequencyResponse2026,
  title = {Analytical Frequency Response of Pulsatile Viscoelastic Channel Flow},
  author = {Fan, Duosi and Han, Wang and Fu, Qingfei and Xie, Chiyu},
  year = 2026,
  month = jun,
  journal = {Physics of Fluids},
  volume = {38},
  number = {6},
  pages = {063111},
  issn = {1070-6631, 1089-7666},
  doi = {10.1063/5.0341151}
}

@article{groschStabilitySteadyTimedependent1968,
  title = {The Stability of Steady and Time-Dependent Plane {{Poiseuille}} Flow},
  author = {Grosch, Chester E. and Salwen, Harold},
  year = 1968,
  month = oct,
  journal = {J. Fluid Mech.},
  volume = {34},
  number = {1},
  pages = {177--205},
  issn = {0022-1120, 1469-7645},
  doi = {10.1017/S0022112068001837}
}

@article{hallStabilityPoiseuilleFlow1975,
  title = {The Stability of {{Poiseuille}} Flow Modulated at High Frequencies},
  author = {Hall, P.},
  year = 1975,
  month = aug,
  journal = {Proc. R. Soc. Lond. A},
  volume = {344},
  number = {1639},
  pages = {453--464},
  issn = {0080-4630},
  doi = {10.1098/rspa.1975.0113}
}

@article{herbertEnergyBalanceModulated1972,
  title = {The Energy Balance in Modulated Plane {{Poiseuille}} Flow},
  author = {Herbert, D. M.},
  year = 1972,
  month = nov,
  journal = {J. Fluid Mech.},
  volume = {56},
  number = {1},
  pages = {73--80},
  issn = {0022-1120, 1469-7645},
  doi = {10.1017/S0022112072002186}
}

@book{ioossElementaryStabilityBifurcation1990,
  title = {Elementary Stability and Bifurcation Theory},
  author = {Iooss, G{\'e}rard and Joseph, Daniel D.},
  year = 1990,
  edition = {2nd},
  publisher = {Springer-Verlag},
  address = {New York},
  isbn = {978-0-387-97068-4 978-0-387-96675-5}
}

@article{kernFloquetStabilityAnalysis2024,
  title = {Floquet Stability Analysis of Pulsatile Flow in Toroidal Pipes},
  author = {Kern, J. Simon and Lupi, Valerio and Henningson, Dan S.},
  year = 2024,
  month = apr,
  journal = {Phys. Rev. Fluids},
  volume = {9},
  number = {4},
  pages = {043906},
  issn = {2469-990X},
  doi = {10.1103/PhysRevFluids.9.043906}
}

@article{kernTransientLinearStability2021,
  title = {Transient Linear Stability of Pulsating {{Poiseuille}} Flow Using Optimally Time-Dependent Modes},
  author = {Kern, J.S. and Beneitez, M. and Hanifi, A. and Henningson, D.S.},
  year = 2021,
  month = nov,
  journal = {J. Fluid Mech.},
  volume = {927},
  pages = {A6},
  issn = {0022-1120, 1469-7645},
  doi = {10.1017/jfm.2021.743}
}

@article{khalidCentremodeInstabilityViscoelastic2021,
  title = {The Centre-Mode Instability of Viscoelastic Plane {{Poiseuille}} Flow},
  author = {Khalid, Mohammad and Chaudhary, Indresh and Garg, Piyush and Shankar, V. and Subramanian, Ganesh},
  year = 2021,
  month = may,
  journal = {J. Fluid Mech.},
  volume = {915},
  pages = {A43},
  issn = {0022-1120, 1469-7645},
  doi = {10.1017/jfm.2021.60}
}

@article{khalidContinuousPathwayElastoInertial2021,
  title = {Continuous {{Pathway}} between the {{Elasto-Inertial}} and {{Elastic Turbulent States}} in {{Viscoelastic Channel Flow}}},
  author = {Khalid, Mohammad and Shankar, V. and Subramanian, Ganesh},
  year = 2021,
  month = sep,
  journal = {Phys. Rev. Lett.},
  volume = {127},
  number = {13},
  pages = {134502},
  issn = {0031-9007, 1079-7114},
  doi = {10.1103/PhysRevLett.127.134502}
}

@article{khalidRoleFiniteExtensibility2025,
  title = {Role of Finite Extensibility on the Centre-Mode Instability in Viscoelastic Channel Flow},
  author = {Khalid, Mohammad and Badoni, Amit and Dutta, Debanjan and Naidu, Prajwal and Subramanian, Ganesh and Shankar, V.},
  year = 2025,
  month = apr,
  journal = {J. Fluid Mech.},
  volume = {1009},
  pages = {A28},
  issn = {0022-1120, 1469-7645},
  doi = {10.1017/jfm.2025.221}
}

@article{linAsymptoticDragReduction2025,
  title = {Asymptotic Drag Reduction States in Turbulent {{Taylor}} Vortex Flow of Dilute Polymeric Solutions: Interplay between Large-Scale Structures and Polymer Chains Dynamics},
  shorttitle = {Asymptotic Drag Reduction States in Turbulent {{Taylor}} Vortex Flow of Dilute Polymeric Solutions},
  author = {Lin, Fenghui and Song, Jiaxing and Liao, Zi-Mo and Liu, Nansheng and Lu, Xi-Yun and Khomami, Bamin},
  year = 2025,
  month = apr,
  journal = {J. Fluid Mech.},
  volume = {1009},
  pages = {A24},
  issn = {0022-1120, 1469-7645},
  doi = {10.1017/jfm.2025.186}
}

@article{meseguerLinearizedPipeFlow2003,
  title = {Linearized Pipe Flow to {{Reynolds}} Number 107},
  author = {Meseguer, {\'A}. and Trefethen, L.N.},
  year = 2003,
  month = mar,
  journal = {Journal of Computational Physics},
  volume = {186},
  number = {1},
  pages = {178--197},
  issn = {00219991},
  doi = {10.1016/S0021-9991(03)00029-9}
}

@article{montlaurHighorderImplicitTime2012,
  title = {High-order Implicit Time Integration for Unsteady Incompressible Flows},
  author = {Montlaur, A. and Fernandez-Mendez, S. and Huerta, A.},
  year = 2012,
  month = oct,
  journal = {Numerical Methods in Fluids},
  volume = {70},
  number = {5},
  pages = {603--626},
  issn = {0271-2091, 1097-0363},
  doi = {10.1002/fld.2703}
}

@article{ortinStokesLayersOscillatory2020,
  title = {Stokes Layers in Oscillatory Flows of Viscoelastic Fluids},
  author = {Ort{\'i}n, Jordi},
  year = 2020,
  month = jun,
  journal = {Phil. Trans. R. Soc. A.},
  volume = {378},
  number = {2174},
  pages = {20190521},
  issn = {1364-503X, 1471-2962},
  doi = {10.1098/rsta.2019.0521}
}

@article{pierLinearNonlinearDynamics2017,
  title = {Linear and Nonlinear Dynamics of Pulsatile Channel Flow},
  author = {Pier, Beno{\^i}t and Schmid, Peter J.},
  year = 2017,
  month = mar,
  journal = {J. Fluid Mech.},
  volume = {815},
  pages = {435--480},
  issn = {0022-1120, 1469-7645},
  doi = {10.1017/jfm.2017.58}
}

@article{pierOptimalEnergyGrowth2021,
  title = {Optimal Energy Growth in Pulsatile Channel and Pipe Flows},
  author = {Pier, Beno{\^i}t and Schmid, Peter J.},
  year = 2021,
  month = nov,
  journal = {J. Fluid Mech.},
  volume = {926},
  pages = {A11},
  issn = {0022-1120, 1469-7645},
  doi = {10.1017/jfm.2021.702}
}

@article{ramananStabilityViscoelasticShear1999,
  title = {Stability of Viscoelastic Shear Flows Subjected to Steady or Oscillatory Transverse Flow},
  author = {Ramanan, V. V. and Kumar, K. A. and Graham, M. D.},
  year = 1999,
  month = jan,
  journal = {J. Fluid Mech.},
  volume = {379},
  pages = {255--277},
  issn = {0022-1120, 1469-7645},
  doi = {10.1017/S002211209800322X}
}

@misc{rameshFloquetStabilityAnalysis,
  title = {Floquet Stability Analysis of Pulsatile Particle-Laden Channel Flow},
  author = {Ramesh, Ananthapadmanabhan and Pier, Beno{\i}t and Mirbod, Parisa},
  year = 2026,
  month = aug,
  howpublished = {\href{https://arxiv.org/abs/2608.04161}{arXiv: 2608.04161}},
  eprint = {2608.04161},
  publisher = {arXiv},
  archiveprefix = {arXiv}
}

@article{sadanandanViscoelasticEffectsStability2002,
  title = {Viscoelastic Effects on the Stability of Wall-Bounded Shear Flows},
  author = {Sadanandan, B. and Sureshkumar, R.},
  year = 2002,
  month = jan,
  journal = {Physics of Fluids},
  volume = {14},
  number = {1},
  pages = {41--48},
  issn = {1070-6631, 1089-7666},
  doi = {10.1063/1.1425847}
}

@article{samantaElastoinertialTurbulence2013,
  title = {Elasto-Inertial Turbulence},
  author = {Samanta, Devranjan and Dubief, Yves and Holzner, Markus and Sch{\"a}fer, Christof and Morozov, Alexander N. and Wagner, Christian and Hof, Bj{\"o}rn},
  year = 2013,
  month = jun,
  journal = {Proc. Natl. Acad. Sci. U.S.A.},
  volume = {110},
  number = {26},
  pages = {10557--10562},
  issn = {0027-8424, 1091-6490},
  doi = {10.1073/pnas.1219666110}
}

@article{shenEfficientSpectralGalerkinMethod1994,
  title = {Efficient {{Spectral-Galerkin Method I}}. {{Direct Solvers}} of {{Second}}- and {{Fourth-Order Equations Using Legendre Polynomials}}},
  author = {Shen, Jie},
  year = 1994,
  month = nov,
  journal = {SIAM J. Sci. Comput.},
  volume = {15},
  number = {6},
  pages = {1489--1505},
  issn = {1064-8275, 1095-7197},
  doi = {10.1137/0915089}
}

@article{sureshkumarLinearStabilityAnalysis1995,
  title = {Linear Stability Analysis of Viscoelastic {{Poiseuille}} Flow Using an {{Arnoldi}}-Based Orthogonalization Algorithm},
  author = {Sureshkumar, R. and Beris, Antony N.},
  year = 1995,
  month = feb,
  journal = {Journal of Non-Newtonian Fluid Mechanics},
  volume = {56},
  number = {2},
  pages = {151--182},
  issn = {03770257},
  doi = {10.1016/0377-0257(94)01279-Q}
}

@article{thomasLinearStabilityOscillatory2011,
  title = {The Linear Stability of Oscillatory {{Poiseuille}} Flow in Channels and Pipes},
  author = {Thomas, Christian and Bassom, Andrew P. and Blennerhassett, P.~J. and Davies, Christopher},
  year = 2011,
  month = sep,
  journal = {Proc. R. Soc. A.},
  volume = {467},
  number = {2133},
  pages = {2643--2662},
  issn = {1364-5021, 1471-2946},
  doi = {10.1098/rspa.2010.0468}
}

@article{tsigklifisAsymptoticStabilityTransient2017,
  title = {Asymptotic Stability and Transient Growth in Pulsatile {{Poiseuille}} Flow through a Compliant Channel},
  author = {Tsigklifis, Konstantinos and Lucey, Anthony D.},
  year = 2017,
  month = jun,
  journal = {J. Fluid Mech.},
  volume = {820},
  pages = {370--399},
  issn = {0022-1120, 1469-7645},
  doi = {10.1017/jfm.2017.163}
}

@article{vonkerczekInstabilityOscillatoryPlane1982,
  title = {The Instability of Oscillatory Plane {{Poiseuille}} Flow},
  author = {Von Kerczek, Christian H.},
  year = 1982,
  month = mar,
  journal = {J. Fluid Mech.},
  volume = {116},
  pages = {91--114},
  issn = {0022-1120, 1469-7645},
  doi = {10.1017/S002211208200038X}
}

@article{wangMaximumDragReduction2023,
  title = {Maximum Drag Reduction State of Viscoelastic Turbulent Channel Flow: Marginal Inertial Turbulence or Elasto-Inertial Turbulence},
  shorttitle = {Maximum Drag Reduction State of Viscoelastic Turbulent Channel Flow},
  author = {Wang, Suming and Zhang, Wenhua and Wang, Xinyi and Li, Xiaobin and Zhang, Hongna and Li, Fengchen},
  year = 2023,
  month = apr,
  journal = {J. Fluid Mech.},
  volume = {960},
  pages = {A12},
  issn = {0022-1120, 1469-7645},
  doi = {10.1017/jfm.2023.151}
}

@article{yaoLinearEnergyAnalysis2026,
  title = {Linear Energy Analysis of the Elastic Disturbances in Viscoelastic Channel Flows: A New Perspective from the Geometric Decomposition},
  shorttitle = {Linear Energy Analysis of the Elastic Disturbances in Viscoelastic Channel Flows},
  author = {Yao, Zhenze and Zhang, Mengqi and Luo, Kang and Yi, Hong-Liang},
  year = 2026,
  month = sep,
  journal = {J. Fluid Mech.},
  volume = {1042},
  pages = {A50},
  issn = {0022-1120, 1469-7645},
  doi = {10.1017/jfm.2026.11985}
}

@article{zhangFlowInstabilityStokes2026,
  title = {Flow Instability in {{Stokes}} Layer of {{Carreau}} Fluids},
  author = {Zhang, Mengqi and Wan, Dongdong and Tan, Huanshu},
  year = 2026,
  month = jul,
  journal = {Phys. Rev. Fluids},
  volume = {11},
  number = {7},
  pages = {073902},
  issn = {2469-990X},
  doi = {10.1103/gx9j-71xm}
}

@article{zhangLinearStabilityAnalysis2013,
  title = {Linear Stability Analysis of Channel Flow of Viscoelastic {{Oldroyd-B}} and {{FENE-P}} Fluids},
  author = {Zhang, Mengqi and Lashgari, Iman and Zaki, Tamer A. and Brandt, Luca},
  year = 2013,
  month = dec,
  journal = {J. Fluid Mech.},
  volume = {737},
  pages = {249--279},
  issn = {0022-1120, 1469-7645},
  doi = {10.1017/jfm.2013.572}
}

@article{zhangMaximumDissipationReduction2025,
  title = {Maximum {{Dissipation Reduction}} in {{Bulk Polymeric Turbulence}}},
  author = {Zhang, Yi-Bao and Wang, Feng and Peng, Sheng-Hong and Xi, Heng-Dong},
  year = 2025,
  month = oct,
  journal = {Phys. Rev. Lett.},
  volume = {135},
  number = {15},
  pages = {154001},
  issn = {0031-9007, 1079-7114},
  doi = {10.1103/vxvs-zdbt}
}

\end{document}